\documentclass[twocolumn,fleqn]{article}

\usepackage{arxiv}

\usepackage{amsmath}
\usepackage{fontspec}
\usepackage{unicode-math}
\renewcommand{\boldsymbol}[1]{\symbfit{#1}}

\usepackage{graphicx}
\usepackage{booktabs}
\usepackage{xcolor}
\usepackage[round]{natbib}
\usepackage[colorlinks=true, allcolors=cud-blue, hyperfootnotes=false]{hyperref}
\usepackage{url}
\usepackage{doi}

\graphicspath{{./}}

\usepackage[final,commandnameprefix=ifneeded]{changes}
\definecolor{cud-vermilion}{HTML}{D55E00}
\definecolor{cud-blue}{HTML}{0072B2}
\definecolor{cud-bluish-green}{HTML}{009E73}
\definechangesauthor[name=r1, color=cud-vermilion]{r1}
\definechangesauthor[name=r2, color=cud-blue]{r2}
\definechangesauthor[name=r3, color=cud-bluish-green]{r3}

\NewDocumentEnvironment{keypoints}{+b}{}{}
\addtofrontmatter{%
  \par
}
\newenvironment{datres}{\setcounter{secnumdepth}{0}\section*{Data and Resources}}{}
\newenvironment{ack}{\section*{Acknowledgments}}{}
\newcommand{\colrule}{\midrule}
\newcommand{\botrule}{\bottomrule}
\newcommand{\tabnotefont}{\footnotesize}
\newsavebox{\tblbox}
\makeatletter
\newcommand{\tbl}[3]{%
  \setlength{\abovecaptionskip}{0pt}%
  \setlength{\belowcaptionskip}{7pt}%
  \caption{#1}%
  \raggedright\small
  \if@twocolumn\else\setlength{\columnwidth}{0.5\textwidth}\fi
  \sbox{\tblbox}{#2}%
  \begin{minipage}{\wd\tblbox}
    \hrule height \heavyrulewidth
    \vskip \belowrulesep
    \usebox{\tblbox}\par
    \vskip 3pt
    {\footnotesize #3\par}
  \end{minipage}%
}
\makeatother

\title{Near-surface S-wave attenuation and its uncertainty from a ten-level vertical array}

\usepackage{authblk}

\newbox{\orcid}\sbox{\orcid}{\includegraphics[scale=0.06]{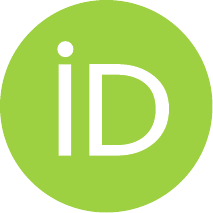}}
\author[1]{%
  Harusato~Kimura\hspace{1mm}\href{https://orcid.org/0009-0006-9389-3080}{\usebox{\orcid}}%
  \thanks{Corresponding author: \href{mailto:kimura.h.596d@m.isct.ac.jp}{\texttt{kimura.h.596d@m.isct.ac.jp}}}%
}
\author[2]{Kimitoshi~Sakai}
\author[2]{Daiki~Yamashita}
\author[3]{Hiroko~Imamura}
\author[1]{Hitoshi~Morikawa}
\affil[1]{Institute of Science Tokyo, Yokohama, Japan}
\affil[2]{Railway Technical Research Institute, Kokubunji, Japan}
\affil[3]{ImamuLab, Yokohama, Japan}

\hypersetup{
  pdftitle  = {Near-surface S-wave attenuation and its uncertainty from a ten-level vertical array},
  pdfauthor = {Harusato Kimura, Kimitoshi Sakai, Daiki Yamashita, Hiroko Imamura, Hitoshi Morikawa},
}

\begin{document}
\maketitle

\begin{abstract}
  The attenuation of shallow sediments controls how strongly earthquake ground motion is amplified, yet it is far harder to constrain than velocity.
  Vertical-array inversions usually return one best-fitting value per layer, leaving open whether it is constrained by the data or reflects trade-offs among layers.
  Here we estimate the $S$-wave damping constant $h = (2Q_s)^{-1}$ of each layer, with its posterior distribution, from a ten-level vertical array that samples the upper 58~m of sediments at Omoto, Iwate, Japan.
  The spectral ratios of 73 weak-motion records to the bedrock sensor show troughs much shallower than one-dimensional viscoelastic theory predicts, so we use only the heights and frequencies of the first three spectral peaks.
  The posterior is sampled with a Laplace likelihood whose scale parameters absorb the model misfit and that is corrected for correlated residuals.
  For a two-layer model divided at a geological boundary at 26.5~m, $h$ is 2.1\% (16--84\% range, 1.4--2.7\%) in the upper layer and 1.1\% (0.6--1.7\%) in the lower layer, corresponding to $Q_s$ of 24 and 44.
  The two values trade off, but both are clearly constrained relative to the prior.
  The posterior is about twice as wide as the scatter from bootstrap resampling of the earthquakes, as expected when the likelihood accounts for model misfit.
  With three or more layers, some layers remain poorly constrained and point estimates become unstable.
  The number of constrainable layers is set not by the number of sensors but by the usable peaks, their sensitivity to each layer and how well theory reproduces them.
  We find no clear frequency dependence of $Q_s$ between 0.3 and 5.3~Hz.
  These results show that posterior distributions, rather than point estimates, are needed to judge which features of an attenuation profile are supported by the data.
\end{abstract}

\begin{keypoints}
  \item 
    Layer-specific $S$-wave damping and its posterior are estimated from spectral peaks of a ten-level array.
  \item 
    Damping of two layers is constrained despite their trade-off; with three or more, some layers are not.
  \item 
    The number of constrainable layers is set by the spectral peaks, not by the number of sensors.
\end{keypoints}

\section{Introduction}

Estimating the attenuation structure of near-surface sediments is important for the accurate prediction of earthquake ground motion.
The importance of the velocity structure is well recognized, and many methods have been proposed to estimate it.
The importance of the attenuation structure is also recognized, but it is more difficult to estimate than the velocity structure, and no standard method for its estimation has been established.

Vertical arrays offer a direct way to estimate attenuation and have long been used for this purpose, but few studies have used vertical arrays with a sufficient density of sensors.
Attenuation estimation with vertical arrays developed through the comparison of incident and surface-reflected waves in borehole records \citep{Fukushima1992} and through inversions that fit one-dimensional (1D) multiple-reflection theory to surface-to-borehole spectral ratios \citep{Satoh1995,Satoh2006,DeMartin2010}.
The methods have since diversified to include time-domain waveform inversion \citep{Assimaki2008}, the use of wavefields obtained by deconvolution between sensors \citep{Parolai2010,Parolai2012,Parolai2013,Fukushima2016,Raub2016}, and joint inversion with dispersion curves \citep{Seylabi2020}.
Most of these studies used vertically sparse arrays, consisting of two sensors at the surface and the borehole bottom or of four to five sensors distributed over depths of several hundred meters to 2~km \citep[e.g.,][]{Fukushima1992,Satoh2006,Raub2016,Nishizaka2025}.
Their targets were also often the average attenuation of deep structures that include sedimentary and crystalline rocks, and only a limited number of studies have estimated the attenuation of individual layers within shallow unconsolidated sediments, where nonlinearity and amplification are concentrated in strong-motion prediction \citep[e.g.,][]{Satoh1995,Dreossi2024}.
Regarding the reliability of the estimates, previous studies examined the stability of the solution by changing the initial values or random seeds of the optimization \citep{Satoh2006,DeMartin2010}, discussed the resolution on the basis of a linearized sensitivity matrix \citep{Parolai2012}, or expressed the epistemic uncertainty as a range using a logic tree of analysis conditions \citep{Nishizaka2025}; however, almost no study has directly shown the posterior distributions of the attenuation of individual layers and the trade-offs among them.
As for the number of layers, \citet{Parolai2012,Parolai2013} noted that it should be consistent with the number of sensors because placing more layers than sensors produces artifacts, but how many attenuation layers can actually be constrained with a dense array has not been examined.

In this study, we estimate the velocity and attenuation structures of the ground from earthquake records of a very dense vertical array in near-surface sediments.
We target the sediments in the upper several tens of meters and focus on how finely their attenuation can be divided into layers and still be constrained by the data.
By sampling with the Markov chain Monte Carlo (MCMC) method, using a likelihood that accounts for model misfit and correlated residuals, we also examine the uncertainty of the attenuation estimates and the trade-offs among layers.
Attenuation estimated from vertical arrays is known not to be constant with frequency but to vary as a power law or bilinearly \citep[e.g.,][]{Fukushima1992,Satoh1995,Satoh2006,Fukushima2016}, and we also examine whether this holds for sediments at such shallow depths.

\section{Data}

\begin{figure}
\centering
\includegraphics{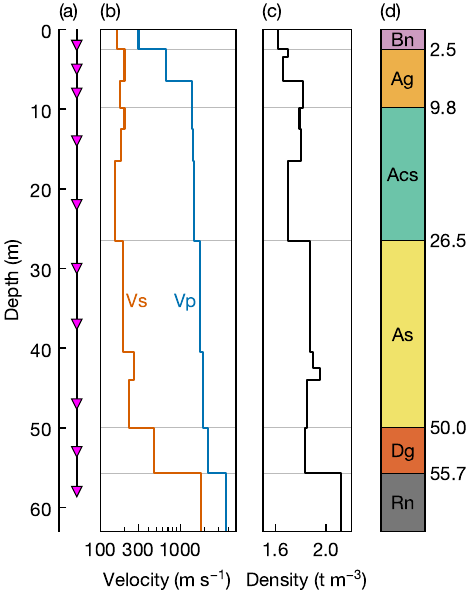}
\caption{Borehole information at the Omoto site. (a) Depths of the ten accelerometers (triangles; GL$-$2 to GL$-$58~m). (b) $P$- and $S$-wave velocities and (c) density from the PS logging. (d) Geological units: Bn, fill; Ag, Holocene gravelly soil; Acs, Holocene alternation of sand and silt; As, Holocene sandy soil; Dg, Pleistocene gravel; Rn, bedrock (sandstone and slate). Numbers on the right are the depths (m) of the unit boundaries. The deepest sensor is located in the bedrock, which is treated as the basement.}
\label{fig01}
\end{figure}

\begin{figure}
\centering
\includegraphics{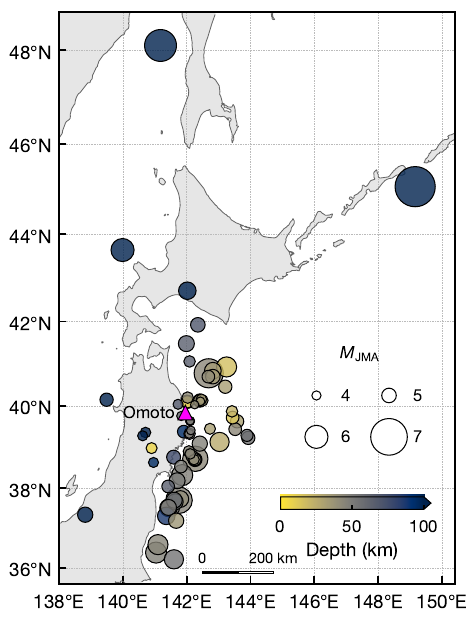}
\caption{Epicenters of the 73 earthquakes used in this study (circles) and the Omoto site (triangle). Circle size scales with $M_\mathrm{JMA}$ and fill color indicates the focal depth. The events are listed in Table~\ref{tab01}. The color scale saturates at 100~km; eight events (Nos.~7, 9, 29, 31, 48, 53, 55, and 70) have focal depths of 128--619~km.}
\label{fig02}
\end{figure}

\begin{table*}[p]
\tbl{Earthquakes Used in This Study\label{tab01}}
{\begin{tabular*}{\textwidth}{@{\extracolsep{\fill}}rlrrrrrrr@{}} %
\multicolumn{1}{c}{\textbf{No.}} & \multicolumn{1}{c}{\textbf{Origin Time (UTC)}} & \multicolumn{1}{c}{\textbf{Latitude}} & \multicolumn{1}{c}{\textbf{Longitude}} & \multicolumn{1}{c}{\textbf{Depth}} & \multicolumn{1}{c}{\textbf{$\boldsymbol{M}_{\textbf{JMA}}$}} & \multicolumn{1}{c}{\textbf{$\boldsymbol{\Delta}$}} & \multicolumn{1}{c}{\textbf{BAZ}} & \multicolumn{1}{c}{\textbf{PGA$_{\textbf{T}}$}}\\
& \multicolumn{1}{c}{\textbf{(yyyy-mm-dd hh:mm:ss)}} & \multicolumn{1}{c}{\textbf{(\textdegree N)}} & \multicolumn{1}{c}{\textbf{(\textdegree E)}} & \multicolumn{1}{c}{\textbf{(km)}} & & \multicolumn{1}{c}{\textbf{(km)}} & \multicolumn{1}{c}{\textbf{(\textdegree)}} & \multicolumn{1}{c}{\textbf{(cm/s$^{\textbf{2}}$)}}\\
\colrule
1 & 2019-11-29 04:01:39 & 39.13 & 143.03 & 26 & 5.6 & 121 & 130 & 0.72\\
2 & 2019-12-02 23:25:17 & 40.20 & 142.03 & 42 & 4.5 & 40 & 9 & 4.25\\
3 & 2019-12-08 03:22:50 & 39.45 & 142.73 & 32 & 4.4 & 79 & 123 & 0.79\\
4 & 2019-12-11 09:39:07 & 37.73 & 141.80 & 41 & 5.3 & 235 & 183 & 0.53\\
5 & 2019-12-22 12:33:43 & 38.98 & 140.90 & 7 & 4.4 & 132 & 224 & 1.16\\
6 & 2019-12-26 09:26:38 & 38.53 & 141.82 & 49 & 4.7 & 146 & 185 & 0.40\\
7 & 2020-01-03 01:19:10 & 40.15 & 139.49 & 204 & 4.8 & 213 & 280 & 0.55\\
8 & 2020-02-12 10:37:18 & 37.31 & 141.36 & 87 & 5.4 & 286 & 191 & 0.75\\
9 & 2020-02-13 10:33:45 & 45.06 & 149.16 & 155 & 7.2 & 828 & 43 & 1.40\\
10 & 2020-02-25 06:39:44 & 39.44 & 143.52 & 43 & 4.7 & 141 & 108 & 0.20\\
11 & 2020-03-02 00:47:41 & 39.63 & 143.58 & 31 & 4.8 & 141 & 99 & 0.24\\
12 & 2020-03-24 11:13:15 & 40.03 & 142.25 & 41 & 3.8 & 33 & 50 & 1.25\\
13 & 2020-03-28 00:57:51 & 41.92 & 142.35 & 70 & 5.0 & 234 & 8 & 0.21\\
14 & 2020-04-06 07:41:42 & 39.63 & 142.11 & 48 & 3.8 & 27 & 151 & 1.82\\
15 & 2020-04-20 01:49:37 & 38.84 & 142.11 & 44 & 4.3 & 112 & 173 & 0.22\\
16 & 2020-04-23 19:52:26 & 41.48 & 141.99 & 65 & 5.2 & 182 & 1 & 0.55\\
17 & 2020-04-29 09:25:33 & 39.64 & 142.11 & 49 & 3.7 & 26 & 150 & 1.60\\
18 & 2020-04-30 03:15:20 & 40.84 & 142.82 & 34 & 5.3 & 133 & 33 & 0.77\\
19 & 2020-05-08 21:35:16 & 40.10 & 142.02 & 11 & 4.8 & 29 & 10 & 1.10\\
20 & 2020-05-10 23:58:33 & 36.39 & 141.04 & 47 & 5.8 & 392 & 192 & 0.13\\
21 & 2020-05-13 19:30:26 & 40.10 & 142.02 & 12 & 4.6 & 29 & 10 & 1.61\\
22 & 2020-05-14 21:40:14 & 38.70 & 142.26 & 39 & 4.6 & 129 & 168 & 0.81\\
23 & 2020-05-15 16:48:32 & 40.11 & 142.43 & 35 & 3.9 & 50 & 53 & 0.56\\
24 & 2020-05-18 03:00:38 & 38.18 & 141.70 & 51 & 5.2 & 186 & 187 & 0.70\\
25 & 2020-05-19 03:17:12 & 37.51 & 141.43 & 50 & 5.4 & 263 & 190 & 0.50\\
26 & 2020-06-12 19:16:23 & 39.29 & 143.89 & 57 & 4.6 & 176 & 110 & 0.23\\
27 & 2020-06-24 22:46:44 & 40.16 & 142.46 & 35 & 4.3 & 56 & 50 & 0.77\\
28 & 2020-07-09 02:54:58 & 39.87 & 143.42 & 22 & 4.5 & 125 & 88 & 0.25\\
29 & 2020-07-28 04:22:20 & 39.28 & 140.62 & 147 & 4.2 & 131 & 242 & 0.35\\
30 & 2020-08-05 17:54:02 & 36.22 & 141.60 & 54 & 5.6 & 404 & 185 & 0.14\\
31 & 2020-08-06 03:06:33 & 37.34 & 138.82 & 186 & 5.1 & 390 & 225 & 0.28\\
32 & 2020-09-03 03:04:52 & 39.41 & 142.13 & 50 & 3.9 & 50 & 163 & 1.28\\
33 & 2020-09-09 02:45:26 & 39.63 & 142.11 & 49 & 3.8 & 27 & 151 & 2.28\\
34 & 2020-09-12 02:44:09 & 38.72 & 142.27 & 43 & 6.2 & 127 & 168 & 3.85\\
35 & 2020-09-12 02:47:04 & 38.70 & 142.23 & 41 & 4.3 & 129 & 170 & 0.30\\
36 & 2020-09-12 02:50:42 & 38.70 & 142.26 & 42 & 4.9 & 129 & 168 & 0.76\\
37 & 2020-09-12 03:49:04 & 38.71 & 142.27 & 42 & 4.7 & 128 & 168 & 0.84\\
38 & 2020-09-13 10:44:42 & 40.70 & 142.68 & 41 & 4.7 & 114 & 32 & 0.43\\
39 & 2020-09-17 00:17:59 & 39.33 & 142.09 & 48 & 4.5 & 58 & 169 & 1.55\\
40 & 2020-09-30 13:58:43 & 38.78 & 142.17 & 43 & 4.6 & 119 & 171 & 0.66\\
41 & 2020-10-05 14:01:14 & 39.33 & 142.08 & 48 & 4.0 & 58 & 170 & 0.72\\
42 & 2020-10-06 06:27:35 & 39.38 & 141.91 & 94 & 4.7 & 51 & 185 & 1.63\\
43 & 2020-11-06 08:56:39 & 40.93 & 143.25 & 17 & 5.7 & 163 & 42 & 0.44\\
44 & 2020-11-20 18:01:23 & 40.13 & 142.49 & 38 & 4.5 & 56 & 54 & 1.14\\
45 & 2020-11-20 22:20:45 & 38.63 & 140.96 & 95 & 4.2 & 160 & 213 & 0.29\\
46 & 2020-11-22 10:05:53 & 36.59 & 141.10 & 45 & 5.7 & 369 & 192 & 0.39\\
47 & 2020-11-26 20:54:30 & 39.76 & 141.83 & 59 & 4.0 & 14 & 231 & 2.71\\
48 & 2020-11-30 22:54:33 & 48.10 & 141.18 & 619 & 6.7 & 920 & 356 & 1.33\\
49 & 2020-12-15 15:35:19 & 39.23 & 143.93 & 53 & 4.8 & 182 & 111 & 0.46\\
50 & 2020-12-20 09:35:47 & 38.70 & 142.26 & 42 & 4.6 & 129 & 168 & 0.33\\
51 & 2020-12-20 17:23:21 & 40.78 & 142.69 & 43 & 6.5 & 122 & 30 & 3.31\\
52 & 2021-01-06 19:13:28 & 39.72 & 143.44 & 14 & 4.7 & 127 & 96 & 0.19\\
53 & 2021-01-12 02:39:42 & 43.64 & 139.99 & 235 & 6.0 & 453 & 340 & 1.01\\
54 & 2021-01-16 08:08:39 & 39.64 & 142.11 & 49 & 3.9 & 26 & 150 & 2.76\\
55 & 2021-01-27 05:06:52 & 42.71 & 142.02 & 128 & 5.4 & 319 & 1 & 0.67\\
\botrule
\end{tabular*}}
{}
\end{table*}

\begin{table*}[t]
\addtocounter{table}{-1}
\tbl{(Continued)}
{\begin{tabular*}{\textwidth}{@{\extracolsep{\fill}}rlrrrrrrr@{}} %
\multicolumn{1}{c}{\textbf{No.}} & \multicolumn{1}{c}{\textbf{Origin Time (UTC)}} & \multicolumn{1}{c}{\textbf{Latitude}} & \multicolumn{1}{c}{\textbf{Longitude}} & \multicolumn{1}{c}{\textbf{Depth}} & \multicolumn{1}{c}{\textbf{$\boldsymbol{M}_{\textbf{JMA}}$}} & \multicolumn{1}{c}{\textbf{$\boldsymbol{\Delta}$}} & \multicolumn{1}{c}{\textbf{BAZ}} & \multicolumn{1}{c}{\textbf{PGA$_{\textbf{T}}$}}\\
& \multicolumn{1}{c}{\textbf{(yyyy-mm-dd hh:mm:ss)}} & \multicolumn{1}{c}{\textbf{(\textdegree N)}} & \multicolumn{1}{c}{\textbf{(\textdegree E)}} & \multicolumn{1}{c}{\textbf{(km)}} & & \multicolumn{1}{c}{\textbf{(km)}} & \multicolumn{1}{c}{\textbf{(\textdegree)}} & \multicolumn{1}{c}{\textbf{(cm/s$^{\textbf{2}}$)}}\\
\colrule
56 & 2021-01-28 19:24:26 & 40.04 & 141.73 & 68 & 4.2 & 30 & 319 & 1.22\\
57 & 2021-02-13 14:51:42 & 37.66 & 141.64 & 56 & 5.2 & 244 & 187 & 0.33\\
58 & 2021-02-13 18:25:28 & 39.09 & 142.41 & 47 & 5.1 & 92 & 155 & 2.07\\
59 & 2021-02-14 07:31:50 & 37.52 & 141.43 & 50 & 5.2 & 262 & 190 & 0.41\\
60 & 2021-02-15 12:26:04 & 37.52 & 141.49 & 48 & 5.5 & 261 & 189 & 0.37\\
61 & 2021-02-19 16:16:27 & 40.70 & 142.82 & 34 & 5.0 & 120 & 37 & 0.46\\
62 & 2021-02-26 11:31:35 & 41.06 & 142.09 & 65 & 4.5 & 136 & 5 & 0.32\\
63 & 2021-03-08 23:29:58 & 38.76 & 141.59 & 76 & 4.9 & 124 & 195 & 1.16\\
64 & 2021-03-13 17:16:54 & 40.13 & 142.41 & 40 & 4.6 & 50 & 50 & 0.72\\
65 & 2021-03-17 08:28:49 & 37.70 & 141.61 & 57 & 5.2 & 240 & 187 & 0.86\\
66 & 2021-03-20 00:26:25 & 40.13 & 142.41 & 39 & 4.8 & 50 & 50 & 1.21\\
67 & 2021-04-03 12:58:26 & 38.90 & 142.07 & 45 & 4.5 & 105 & 175 & 0.77\\
68 & 2021-04-18 00:29:11 & 38.32 & 141.86 & 48 & 5.8 & 169 & 183 & 1.58\\
69 & 2021-04-19 04:06:22 & 38.04 & 141.42 & 65 & 4.7 & 206 & 193 & 0.37\\
70 & 2021-05-01 00:10:06 & 39.36 & 140.71 & 144 & 4.3 & 120 & 244 & 0.57\\
71 & 2021-05-04 18:10:46 & 37.19 & 141.67 & 36 & 5.1 & 296 & 185 & 0.15\\
72 & 2021-05-13 23:58:14 & 37.70 & 141.76 & 46 & 6.3 & 239 & 184 & 2.31\\
73 & 2021-05-26 21:04:02 & 40.46 & 143.21 & 32 & 4.8 & 127 & 57 & 0.38\\
\botrule
\end{tabular*}}
{\par\vspace{2pt}\noindent{\tabnotefont Hypocenters and magnitudes are from the Japan Meteorological Agency (JMA). $\Delta$, epicentral distance; BAZ, back azimuth from the site to the epicenter; PGA$_{\rm T}$, peak transverse acceleration at GL$-$58~m after 0.2--20~Hz band-pass filtering. All listed events satisfy PGA$_{\rm T} \le 5$~cm/s$^2$ and the signal-to-noise criterion described in the text.}}
\end{table*}

We operate a dense vertical array at Omoto, Iwate, Japan.
Ten sensors are installed between GL$-$2 and GL$-$58~m, giving a mean sensor spacing of 6.22~m.
The sensors are M-A351 digital-output MEMS accelerometers (Seiko Epson Corporation) installed in series in a single borehole.
PS logging and density logging were conducted in the borehole, and the geological structure around it is also known (Figure~\ref{fig01}).
The $S$-wave velocity at the bottom is 1809~m/s, which provides a sufficient contrast with the overlying sediments, and we treat this layer as the basement.
The sensor depths are also shown in Figure~\ref{fig01}.

From the earthquake records of this ten-level array, we selected 73 earthquakes that have a sufficient signal-to-noise ratio and for which the ground response can be regarded as linear.
As candidates, we took the 104 earthquakes for which a seismic intensity of 1 or greater was observed at any of the four seismic intensity stations within 15~km of the site (Miyako-shi Taro, Tanohata-mura Tanohata, Tanohata-mura Yakuba, and Iwaizumi-cho Iwaizumi) in the Seismic Intensity Database of the Japan Meteorological Agency (JMA; see Data and Resources) between 4 November 2019 and 30 May 2021.
For each candidate, the theoretical $P$- and $S$-wave arrival times for its epicentral distance and focal depth were obtained from the JMA2001 travel-time table \citep{Ueno2002}, and a 240-s record starting 15~s before the theoretical $P$-wave arrival (rounded to 1~s) was extracted from the continuous records.
A fourth-order Butterworth filter with a passband of 0.2--20~Hz was applied to the acceleration waveforms in both the forward and reverse directions.
The records are sampled at 200~Hz and were downsampled to 100~Hz after the band-pass filtering.
Of the 104 earthquakes, the 97 with a peak ground acceleration (PGA) of the transverse component at the deepest sensor of 5~cm/s$^2$ or less were regarded as being within the linear range.
Of these, we used the 73 earthquakes for which the signal-to-noise amplitude ratios of both the transverse and radial components at the deepest sensor are 3 or greater in all of the bands of $\pm$5\% around the first three theoretical peak frequencies computed from the PS-logging structure (0.98, 2.73, and 4.73~Hz).
The $S$-wave onset was taken as the time that minimizes the Akaike information criterion \citep{Akaike1974}, computed directly from the waveform following \citet{Maeda1985}, within $\pm$5~s of the theoretical $S$-wave arrival for the transverse component at the deepest sensor.
To prevent the $P$-wave onset from falling within this range for nearby earthquakes, however, the start of the range was not allowed to precede the midpoint between the theoretical $P$- and $S$-wave arrival times.
The signal was the Fourier amplitude spectrum of the 80-s window starting 2~s before this $S$-wave onset, and the noise was that of the window from the beginning of the record to 3~s before the theoretical $P$-wave arrival (11.5--12.5~s long); the mean amplitude within each band was computed after correcting for the difference in window length.
Because the noise window is short and provides only about one independent frequency point near 1~Hz, we used the median over the 104 earthquakes as the mean noise amplitude common to all earthquakes, rather than the value of each earthquake, and defined the signal-to-noise amplitude ratio as the ratio of the mean signal amplitude to this common noise amplitude.
The mean noise amplitude at the deepest sensor varies little among earthquakes: for every band and component, the 16--84\% range over the 104 earthquakes lies between 0.50 and 1.65 times the median.
The length of the signal window was made common to all earthquakes, following previous studies that used a window of fixed length from the $S$-wave onset \citep{Satoh1995,Satoh2006,Nishizaka2025}, and was set to a relatively long 80~s so as not to miss the energy of multiple reflections in the near-surface structure.
The selected earthquakes are listed in Table~\ref{tab01} and shown in Figure~\ref{fig02}.

\begin{figure*}
\centering
\includegraphics{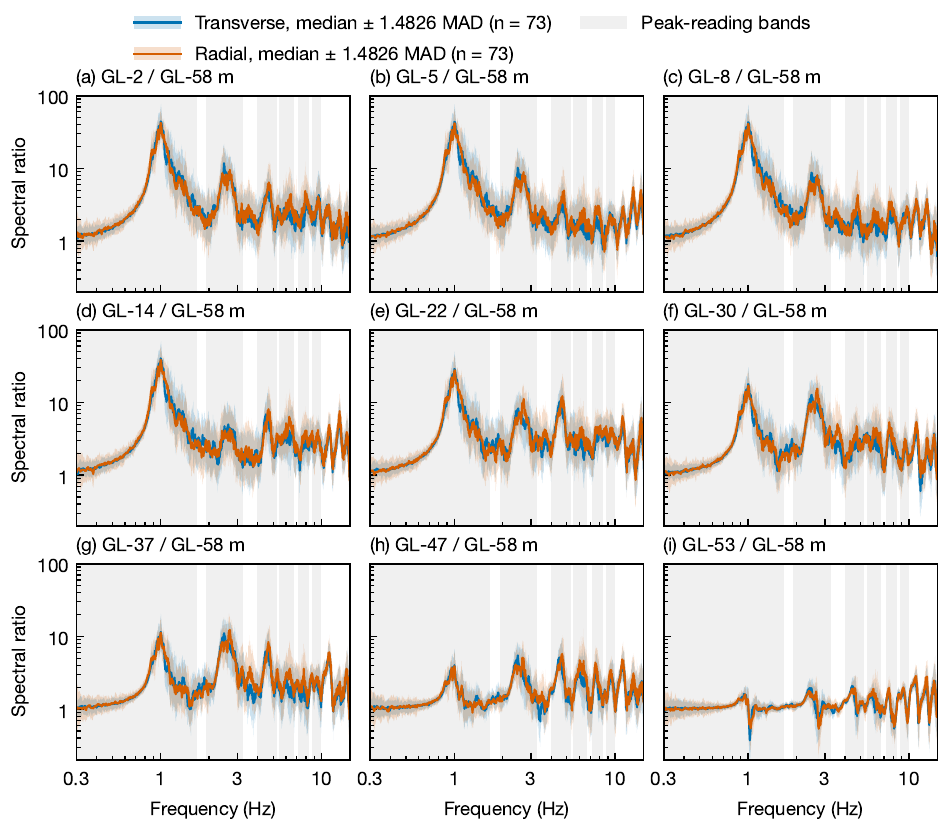}
\caption{Spectral ratios of the Fourier amplitude spectra at each sensor to that at GL$-$58~m for the transverse (blue) and radial (orange) components. Lines are the medians over the 73 earthquakes and shaded bands the median $\pm$ 1.4826~MAD, both computed for $\log_{10}$ of the unsmoothed spectral ratios. Gray bands mark the frequency ranges in which the first six peaks are read; the first three are used in the main analysis.}
\label{fig03}
\end{figure*}

The spectral ratios obtained from these earthquakes agree closely between the radial and transverse components; vertical incidence can therefore be assumed.
The horizontal components were separated into the radial and transverse components by assuming that the waves arrive from the back azimuth of each earthquake at the array.
The analysis window was the signal window described above (80~s from 2~s before the $S$-wave onset), and the Fourier amplitude spectra were computed after applying a 2-s cosine taper at each end.
For each earthquake, the ratios of the Fourier amplitude spectra were taken with respect to the deepest sensor at GL$-$58~m.
The Fourier amplitude spectra and the spectral ratios were not smoothed at this stage, to avoid blunting the peaks and troughs.
Figure~\ref{fig03} shows the median of the spectral ratios over earthquakes and the range of the median absolute deviation (MAD) multiplied by 1.4826 (hereafter referred to as the normalized MAD, NMAD).
Both statistics were computed for the common logarithm of the spectral ratios; the range thus corresponds to the median multiplied and divided by a common factor.
To reduce the influence of outliers, we used robust statistics rather than the ordinary mean and standard deviation.
When the errors follow a normal distribution, the MAD is 1/1.4826 times the standard deviation, and the above factor makes it agree with the standard deviation.
The medians of the spectral ratios of the radial and transverse components agree in almost all panels, suggesting that the wave propagation can be modeled by 1D multiple reflection under the assumption of vertical incidence.
This is consistent with the fact that this study targets sediments within several tens of meters of the surface and that, as seen in Figure~\ref{fig01}, the $S$-wave impedance contrast between the basement and the layer immediately above it is as large as 4.53.

\section{Method}

\subsection{Peak Extraction}

Because part of the observed wavefield departs from 1D viscoelastic behavior, we estimate the attenuation using only the vicinity of the peaks rather than the whole spectral ratios.
In Figure~\ref{fig03}, the spectral ratios show pronounced peaks, whereas pronounced troughs that fall far below unity are not seen.
This suggests that energy leaks into frequencies that should be spectral nodes, which is difficult to reproduce as 1D viscoelastic behavior.
Consequently, when we attempted to estimate the attenuation from the whole spectral ratios, the attenuation was adjusted so as to fill the troughs, and unrealistic attenuation was obtained.
We therefore avoid the troughs, which are affected by this leakage of energy, and estimate the attenuation from the peaks alone.
An objective function that depends only on the frequencies and amplitudes of the peaks was also used by \citet{DeMartin2010} to deal with a case in which part of the spectral ratio departs from 1D theory because of directional effects.

We fitted a Lorentzian peak to each peak of the spectral ratios and obtained the peak height $y_{ecjk}$, expressed as the common logarithm of the spectral ratio, and the peak position $\phi_{ecjk}=\log_{10} f_{ecjk}$ while reducing the influence of noise.
The subscripts $e$, $c$, $j$, and $k$ denote the earthquake, the component (radial or transverse), the sensor (i.e., the depth), and the peak, respectively.
First, we set the band in which each peak is searched for as a range with a half-width of 0.7~Hz, common to all depths, earthquakes, and components.
The center of each band was initialized from the peak frequency of the theoretical spectral ratio without attenuation computed from the PS-logging structure.
Because the observed peak frequencies deviate from the theoretical values by several percent, we then moved the center to the median of the peak frequencies read within the band by the procedure described below, taken over all depths, earthquakes, and components.
This update was repeated until the shift of the center was no larger than the frequency step.
For the smoothing around each peak, we applied a Parzen window with a bandwidth of 0.04 times the center frequency $f_c$ of each band to the common logarithm of the spectral ratios.
Because $f_c$ approximately corresponds to the peak position, smoothing with a bandwidth that depends on it prevents the peaks from being unduly blunted by the smoothing and the attenuation from being overestimated.
We represent each peak by the Lorentzian function, which is commonly used for resonance peaks \citep[e.g.,][]{Thomson2015}:
\begin{eqnarray}
  y(f) = y_0 - \frac{1}{2}\log_{10} \left(1 + \left( \frac{f-f_0}{w/2}\right)^2\right),
  \label{e:lorentz}
\end{eqnarray}
where $y(f)$ is the common logarithm of the spectral ratio, $f$ is the frequency, $y_0$ the height, $f_0$ the peak frequency, and $w$ the full width at half maximum of the squared spectral ratio (the half-power bandwidth).
The function was fitted over a range of $\pm 0.05 f_c$, centered on the maximum within the band for the earthquake-averaged and theoretical spectral ratios and on $f_0^{\mathrm{ref}}$ (defined below) for the individual earthquakes.
To judge whether a peak actually exists in each band, the smoothed logarithmic spectral ratio averaged over earthquakes was first fitted to equation~(\ref{e:lorentz}) by the Gauss--Newton method for each peak band of each depth and component.
If the fit diverged, the maximum lay at the lower or upper limit of the band, $f_0$ fell outside the band, or $f_0\pm w/2$ did not lie within the band, the peak of that depth and component was regarded as invalid and was excluded for all earthquakes.
The $f_0$ and $w$ obtained in this step are denoted by $f_0^{\mathrm{ref}}$ and $w^{\mathrm{ref}}$.
Then, for each peak band of each earthquake, depth, and component, the smoothed spectral ratio was fitted to equation~(\ref{e:lorentz}) by the least-squares method, under the constraints that $f_0^{\mathrm{ref}} - 0.5\,w^{\mathrm{ref}} < f_0 < f_0^{\mathrm{ref}} + 0.5\,w^{\mathrm{ref}}$ and that $w$ is no smaller than two frequency bins and no larger than the bandwidth.
The $f_0$ and $y_0$ obtained in this fit were taken as $f_{ecjk}$ and $y_{ecjk}$, with $\phi_{ecjk} = \log_{10}f_{ecjk}$.

\subsection{Estimation of Layer-Specific Attenuation}

\begin{figure}
\centering
\includegraphics{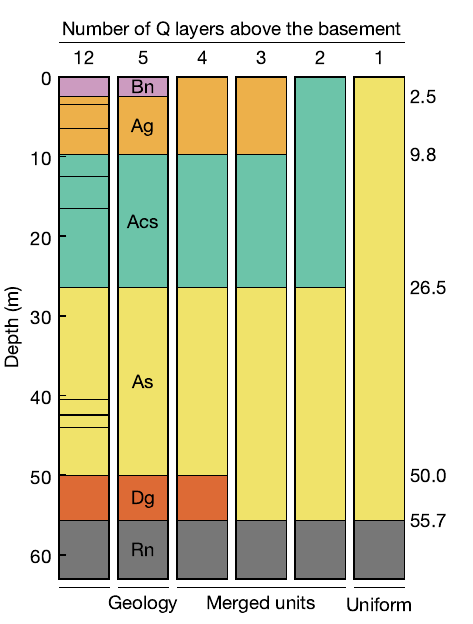}
\caption{Layering cases for the damping estimation. Each column shows how the 12 PS-logging layers above the basement (Rn) are grouped into units of uniform $Q$: the 12-layer case follows the PS logging, the 5-layer case follows the geological units (colors as in Figure~\ref{fig01}), and the 4-, 3-, 2-, and 1-layer cases merge neighboring units. Numbers on the right are the depths (m) of the unit boundaries. The velocity and density structures are the same in all cases.}
\label{fig04}
\end{figure}

Because it is difficult to estimate the attenuation in as much detail as the $S$-wave velocity and density structures (Figure~\ref{fig01}), we prepared several simplified layered structures and estimated the attenuation of each of their layers.
Figure~\ref{fig04} shows the layered structures examined.
Assuming a different attenuation wherever the $S$-wave velocity differs gives a 12-layer model, whereas assuming the same attenuation within each geological unit gives a five-layer model.
As further simplified cases, we prepared models with one to four layers.
For the frequency dependence of the attenuation, we prepared a constant model (frequency independent) and a power-law model,
\begin{eqnarray}
  Q(f) = Q_0 f^\alpha.
\end{eqnarray}

For a model consisting of $K$ layers, the unknowns that describe a structure are $\theta = (h_1, h_2, \ldots, h_i, \ldots, h_K, v, \log_{10} b^{(y)}, \log_{10} b^{(\phi)})$.
Here, $h_i$ is the damping constant of the $i$th layer, $v$ is a multiplier applied uniformly to the $S$-wave velocities of all layers above the basement, and $b^{(\mathcal{C})}$ ($\mathcal{C}$ is $y$ or $\phi$) are the scale parameters used in the MCMC to absorb the discrepancy between theory and observation (described below).
We took the damping constant $h=(2Q)^{-1}$, rather than the $Q$ value commonly used in seismology, as the unknown because its scatter is easier to evaluate than that of $Q$ and its physical meaning is easier to interpret than that of $Q^{-1}$.
Because the velocity structure from the PS logging may not exactly coincide with the velocity structure that explains the actual earthquake motion, we introduced the multiplier $v$ to allow a fine adjustment of the velocity structure.
If the velocities of all layers were adjusted independently, trade-offs would arise among the velocities of the layers and the structure would become difficult to determine; we therefore used a multiplier common to all layers.
The $Q$ of the basement was fixed at 100; the spectral ratios to the deepest sensor depend only on the structure above that sensor, which includes only the uppermost 2.3~m of the basement, and are therefore insensitive to this value.

To estimate the attenuation of each layer, we use a forward calculation that computes the theoretical spectral ratios from the unknown parameters and extracts their peak heights and positions.
First, the theoretical spectral ratios are computed for the velocity structure and a given $\theta$ (excluding $b^{(\mathcal{C})}$) using 1D multiple-reflection theory for $S$ waves \citep{Haskell1960}.
Next, the same smoothing as applied to the observed records is applied to the theoretical spectral ratios around each peak.
These are then fitted to equation~(\ref{e:lorentz}) by the Gauss--Newton method, and the $f_0$ and $y_0$ obtained are taken as $f_{jk}^{\mathrm{th}}$ and $y_{jk}^{\mathrm{th}}$, with $\phi_{jk}^{\mathrm{th}} = \log_{10} f_{jk}^{\mathrm{th}}$.

The signed residuals between $\phi_{jk}^{\mathrm{th}}$ and $y_{jk}^{\mathrm{th}}$ obtained by the forward calculation and $\phi_{ecjk}$ and $y_{ecjk}$ obtained from the observed records are defined as
\begin{eqnarray}
  r^{(\mathcal{C})}_{cjk}(\theta) = \frac{m^{(\mathcal{C})}_{cjk} - \mathcal{C}^{\mathrm{th}}_{jk}(\theta)}{\sigma^{(\mathcal{C})}_{cjk} / \sqrt{N_e}},
\end{eqnarray}
where $m^{(\mathcal{C})}_{cjk}$ and $\sigma^{(\mathcal{C})}_{cjk}$ are the median and the NMAD of $y_{ecjk}$ or $\phi_{ecjk}$ over $e$, respectively, and $N_e$ is the total number of earthquakes used in the analysis.
The denominator $\sigma^{(\mathcal{C})}_{cjk}/\sqrt{N_e}$ is proportional to the standard error of the median $m^{(\mathcal{C})}_{cjk}$, and the constant of proportionality is absorbed in the scale $b^{(\mathcal{C})}$.
A velocity and attenuation structure that explains the observed records can then be obtained by finding the $\theta$ that minimizes the misfit
\begin{eqnarray}
  \mathrm{misfit}(\theta) = \frac{1}{T} \sum_t \left(
  w^{(y)} \left| r^{(y)}_{t}(\theta) \right| + w^{(\phi)} \left| r^{(\phi)}_{t}(\theta) \right|
  \right),
  \label{e:de_misfit}
\end{eqnarray}
where the subscript $t$ is a one-dimensional index over $cjk$ and $T$ is its size.
We set $w^{(\mathcal{C})}=1$ and used differential evolution (DE; \citealp{Storn1997}) as the optimization algorithm.

\subsection{Quantification of Uncertainty and Interlayer Trade-Offs}

\begin{table}
\tbl{Prior Distributions of the Unknowns\label{tab02}}%
{\begin{tabular*}{\columnwidth}{@{\extracolsep{\fill}}ll@{}} %
\textbf{Parameter} & \multicolumn{1}{l}{\textbf{Range}}\\
\colrule
$h_i$ & [0, 0.10] \\
$v$ & [0.9, 1.1] \\
  $\log_{10} b^{(y)}$, $\log_{10} b^{(\phi)}$ & [$-2$, 2] \\
$\alpha$ & [$-1$, 1] \\
\botrule
\end{tabular*}}
{All priors are uniform within the listed ranges. $h_i$, damping constant of layer $i$; $v$, multiplier applied to the $S$-wave velocities of all layers above the basement; $b^{(y)}$ and $b^{(\phi)}$, scale parameters of the Laplace likelihood for the peak-height and peak-frequency residuals; $\alpha$, exponent of $Q \propto f^{\alpha}$ (used only in the frequency-dependent cases).}
\end{table}

To evaluate the uncertainty of the estimates quantitatively, we assume that the normalized signed residual $r^{(\mathcal{C})}_{cjk}(\theta)$ follows a Laplace distribution with scale $b^{(\mathcal{C})}$:
\begin{eqnarray}
  p\left(r^{(\mathcal{C})}_{cjk}(\theta);b^{(\mathcal{C})}\right) =
  \frac{1}{2b^{(\mathcal{C})}}\exp\left(-\frac{\left|r^{(\mathcal{C})}_{cjk}(\theta)\right|}{b^{(\mathcal{C})}}\right).
  \label{e:laplace}
\end{eqnarray}
The log likelihood is then
\begin{eqnarray}
  \ln L(\theta) =&&
  \gamma^{(y)} \left(
  - T \ln(2b^{(y)}) - \frac{1}{b^{(y)}} \sum_t \left| r^{(y)}_t(\theta) \right|
  \right)
  \notag
  \\
  &&+
  \gamma^{(\phi)} \left(
  - T \ln(2b^{(\phi)}) - \frac{1}{b^{(\phi)}} \sum_t \left| r^{(\phi)}_t(\theta) \right|
  \right),
  \label{e:log_like}
\end{eqnarray}
where $\gamma^{(\mathcal{C})}$ is the correction factor for correlation described below.
The scales $b^{(\mathcal{C})}$ are treated as unknowns because 1D multiple-reflection theory cannot fully represent the observed wavefield; that is, no structure reproduces all the peaks.
Treating the scales as unknowns makes it possible to represent the discrepancy between the theory and the observed wavefield.
If the correction factors $\gamma^{(\mathcal{C})}$ and the scales $b^{(\mathcal{C})}$ are equal to 1, the log likelihood is equivalent to the misfit of equation~(\ref{e:de_misfit}), apart from its sign, a constant factor, and an additive constant.

Because the heights of the same peak at different depths are not independent, we estimate the effective number of data relative to the number of residual terms $T$ and down-weight the log likelihood accordingly.
Equation~(\ref{e:log_like}) is the logarithm of the product of the probabilities, which assumes that all residuals are independent.
In reality, however, they are not all independent; for example, all spectral ratios share the scatter of the spectrum in the denominator.
We therefore prevent the posterior distribution from becoming too narrow by multiplying the log likelihood by a constant $\gamma$, that is, by raising the likelihood to the power $\gamma$ (magnitude adjustment; \citealp{Ribatet2012}).
We simplify the conventional magnitude adjustment and take $\gamma$ as the effective number of data $N_{\mathrm{eff}}$ divided by the number of data regarded as independent, $T$.
Furthermore, for simplicity, $N_{\mathrm{eff}}$ is obtained as the participation ratio (PR; e.g., \citealp{Altan2021}) of the correlation matrix, that is, from its eigenvalues $\lambda_i$ as
\begin{eqnarray}
  N_{\mathrm{eff}} = \frac{\left( \sum_i \lambda_i \right)^2}{\sum_i \lambda_i^2}.
\end{eqnarray}
Although $N_{\mathrm{eff}}$ and the PR are, strictly speaking, different quantities, both measure the number of effectively independent components, and we use the PR as $N_{\mathrm{eff}}$.
In addition, the correlation matrix considered here is $53 \times 53$, and the 73 earthquakes used are too few to estimate its eigenvalues stably.
We therefore stabilize the estimate by dividing the elements of the $53 \times 53$ matrix into four classes according to two conditions, namely whether the correlation is between the same components and whether it is between the same peaks, and by replacing each element with the mean within its class.
Because this simplified approach differs from the conventional adjustments, we check whether the width of the resulting posterior distribution is underestimated by comparing it with a bootstrap over earthquakes.

The prior distributions for the MCMC were uniform for all unknowns, with the ranges listed in Table~\ref{tab02}.
We used the affine-invariant ensemble sampler of emcee \citep{Foreman-Mackey2013}.
The number of walkers was the larger of 32 and four times the number of unknowns, the initial positions were distributed uniformly within 5\% of the prior width around the DE solution, and the burn-in was $5\tau$ steps, where $\tau$ is the maximum autocorrelation time.
We measured $\tau$ every 2000 steps and stopped the sampling when the number of steps excluding the burn-in was at least $50\tau$ and the change in the estimate of $\tau$ was 5\% or less.

\section{Results and Discussion}

\begin{figure*}
\centering
\includegraphics{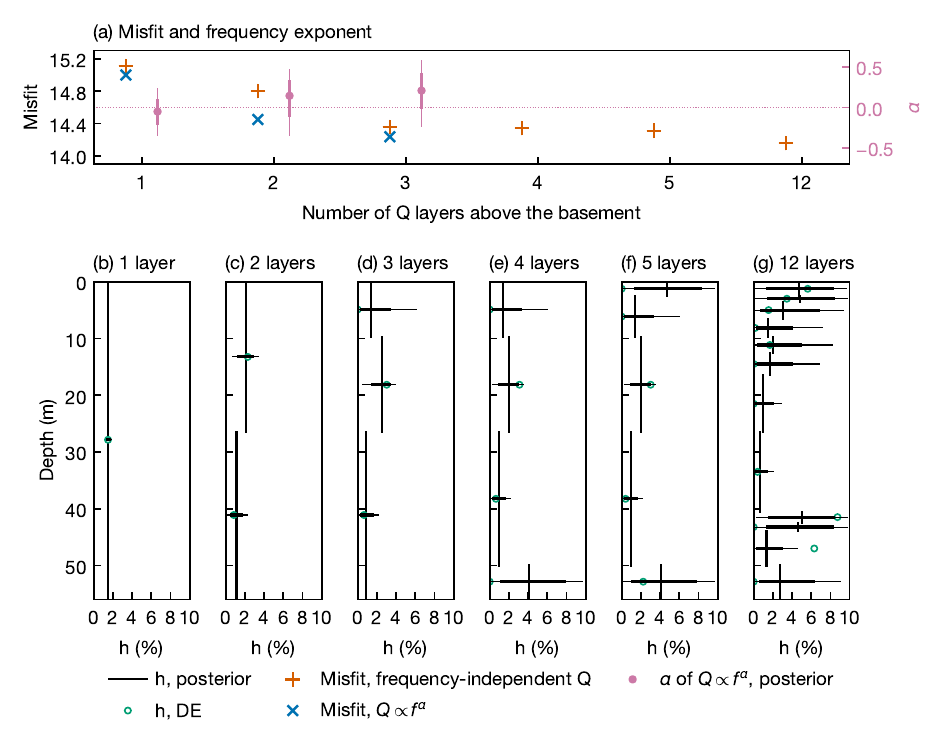}
\caption{Damping constant $h$ estimated for each layering case. (a) Misfit of the differential-evolution solution for frequency-independent $Q$ (plus signs) and for $Q \propto f^{\alpha}$ (crosses; one- to three-layer cases only), and the posterior distribution of the exponent $\alpha$ (right axis; circles, thick, and thin bars are the median, 16--84\%, and 2.5--97.5\% ranges). (b)--(g) Marginal posterior distributions of $h$ in each layer: vertical lines are the medians, thick and thin horizontal bars the 16--84\% and 2.5--97.5\% ranges, and open circles the differential-evolution solutions. Bars spanning the whole prior range (0--10\%) indicate layers not constrained by the data.}
\label{fig05}
\end{figure*}

\begin{figure}
\centering
\includegraphics{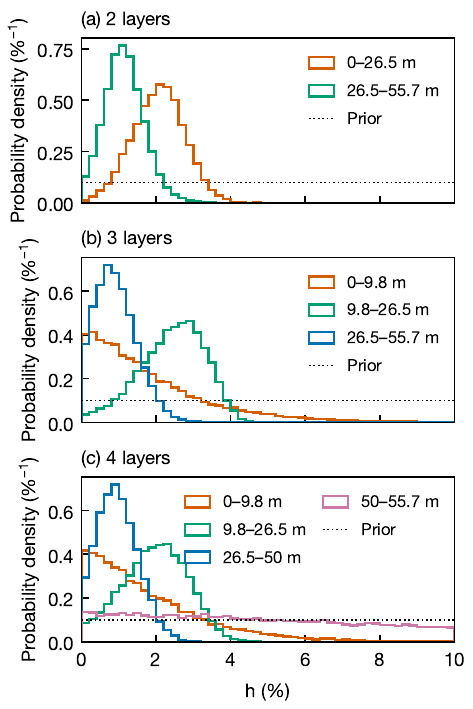}
\caption{Marginal posterior distributions of the damping constant of each layer (histograms) for the (a) two-layer, (b) three-layer, and (c) four-layer models, compared with the density of the uniform prior (dotted line).}
\label{fig06}
\end{figure}

\begin{figure*}
\centering
\includegraphics{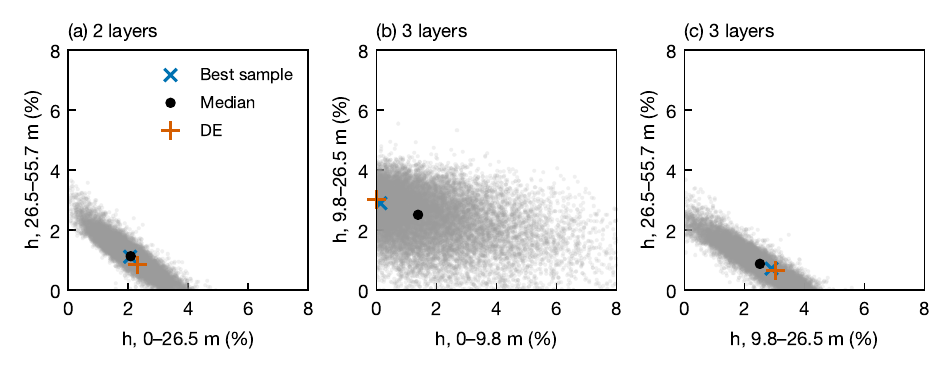}
\caption{Trade-offs between the damping constants of adjacent layers. Gray dots are posterior samples of (a) the two-layer model and (b, c) the three-layer model. Black circles are the marginal posterior medians, orange crosses the differential-evolution solutions, and blue crosses the samples with the highest posterior probability.}
\label{fig07}
\end{figure*}

\begin{figure}
\centering
\includegraphics{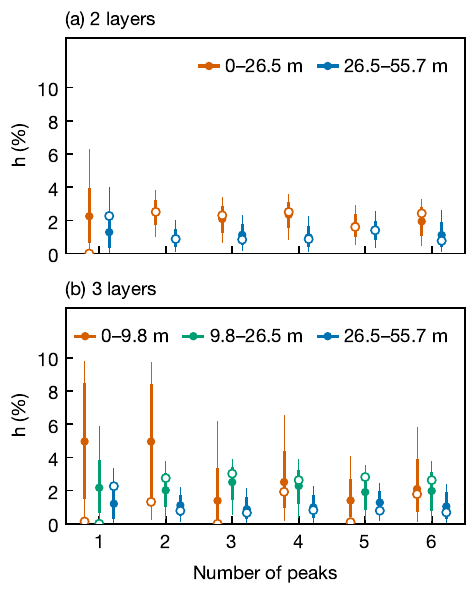}
\caption{Damping constants of (a) the two-layer and (b) the three-layer models as a function of the number of peaks used in the fit. Open circles are the differential-evolution solutions; filled circles and thick and thin bars are the posterior medians, 16--84\%, and 2.5--97.5\% ranges.}
\label{fig08}
\end{figure}

\begin{figure}
\centering
\includegraphics{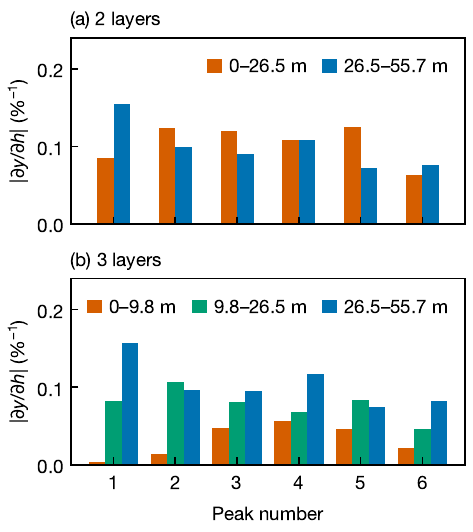}
\caption{Sensitivity of the peak heights of the theoretical spectral ratios to the damping constant of each layer in (a) the two-layer and (b) the three-layer models. Bars show the absolute change in the $\log_{10}$ peak height $y$ per increase of one percentage point in $h$ of each layer for the first six peaks, averaged over the components and sensor depths used in the inversion. The sensitivities are evaluated by central differences around the posterior medians of each model.}
\label{fig09}
\end{figure}

\begin{figure*}
\centering
\includegraphics{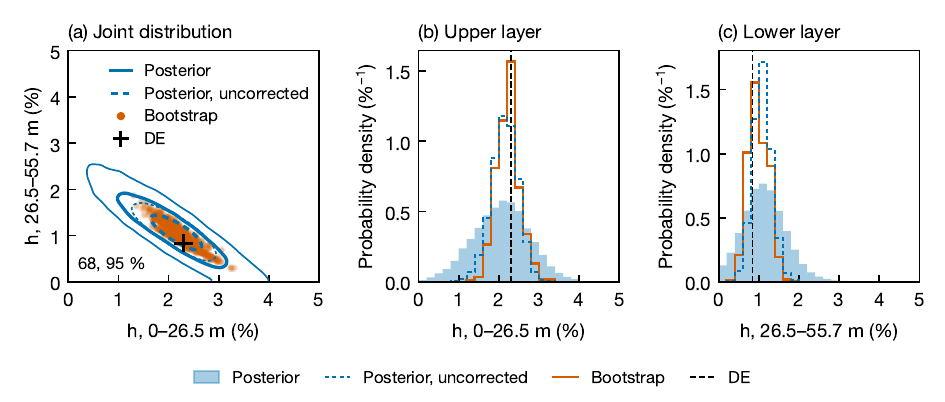}
\caption{Comparison of the posterior distribution with the event bootstrap for the two-layer model. (a) Joint distribution of the damping constants of the two layers: orange dots are the differential-evolution solutions for 1000 resamplings of the 73 earthquakes with replacement, solid contours enclose 68\% and 95\% of the posterior samples, dashed contours the same for the posterior without the correction for correlated residuals ($\gamma = 1$), and the cross is the solution for all 73 earthquakes. (b, c) Marginal distributions of the upper- and lower-layer damping: shading is the posterior distribution, the dashed blue line the uncorrected posterior, the orange line the bootstrap distribution, and the dashed black line the differential-evolution solution for all earthquakes.}
\label{fig10}
\end{figure*}

\subsection{Number of Constrainable Layers}

The posterior distributions of the damping constant $h$ for the layering cases (Figure~\ref{fig05}) show that the number of layers that can be constrained by the data is limited: in the cases with four or more layers, some layers have posterior distributions that cannot be distinguished from the prior distribution.
Figure~\ref{fig05}b--g shows, for each layering case from 1 to 12 layers, the median and the 16--84\% and 2.5--97.5\% ranges of the posterior distribution of $h$, together with the DE solution.
In the 4-, 5-, and 12-layer cases, some layers have posterior ranges that extend over the whole range of the prior distribution (0--10\%).
The marginal posterior distribution of the lowermost layer of the four-layer model shown in Figure~\ref{fig06}c overlaps the density of the prior distribution, and $h$ of this layer is not constrained by the data at all.
Meanwhile, the misfit (Figure~\ref{fig05}a) decreases as the number of layers increases from one to three but hardly changes for four or more layers.
Subdividing the layers further does not improve the explanation of the observations and only increases the number of unconstrained layers.
Layer-specific attenuation can therefore be meaningfully discussed only for the cases with up to three layers.
\citet{Parolai2012} pointed out that, in inversions of vertical-array data, the number of layers should be chosen to be consistent with the number of sensors and that placing more layers than sensors produces artifacts.
Our array has ten sensors, and neither the 5 layers corresponding to the geological units nor the 12 layers corresponding to the PS logging greatly exceeds the number of sensors; nevertheless, the attenuation could be constrained for only two or three layers.
What limits the number of layers that can be constrained is not the number of sensors but the information carried by the peaks of the spectral ratios, that is, the number of usable peaks, their sensitivity to the attenuation of each layer, and how well theory reproduces them, as examined in the next subsection.

Because our aim is to estimate different attenuation for individual layers, we treat the one-layer model as a reference and the two-layer model as the main result.
In the two-layer model, the posterior median and 16--84\% range of $h$ are 2.1 [1.4, 2.7]\% in the upper layer (0--26.5~m) and 1.1 [0.6, 1.7]\% in the lower layer (26.5--55.7~m); although the two are negatively correlated (correlation coefficient of $-0.90$), $h$ is constrained for each layer.
The standard deviations of the posterior distributions of the two layers are 0.24 and 0.18 times that of the prior distribution, which shows that both layers are constrained by the data.
As shown in Figure~\ref{fig06}a, the marginal posterior distributions of both layers have clear peaks that far exceed the density of the prior distribution.
The boundary between the two layers (at a depth of 26.5~m) coincides with the boundary between the Holocene alternation of sand and silt (Acs) and the Holocene sandy soil (As) in the geological units (Figure~\ref{fig01}).
The posterior median of the velocity multiplier $v$ is 0.99; the velocities from the PS logging are only slightly higher than those that explain the earthquake motion and require no large correction.
The estimates using only the transverse component or only the radial component also give values of $h$ for the two layers that agree within their respective 16--84\% ranges (Figure~S1 and Table~S1, available in the supplemental material to this article).

Because no clear frequency dependence was detected in any of the one- to three-layer models, we adopt a frequency-independent $Q$.
In Figure~\ref{fig05}a, the 16--84\% range of $\alpha$ includes $\alpha=0$ in the one- and two-layer cases and has its lower end at $\alpha=0$ in the three-layer case ($[-0.00, 0.40]$); the 2.5--97.5\% range spans both positive and negative values in all three cases, for which the MCMC was performed.
In the two- and three-layer models, however, the distributions are shifted toward positive values as a whole (73\% and 84\% of the samples are positive, respectively), which suggests a positive frequency dependence.
The posterior median of $\alpha$ also tends to increase with the number of layers.
However, the posterior probability that $\alpha$ exceeds, for example, the value of 0.63 reported by \citet{Satoh2006} is less than 0.1\% for one layer, 0.3\% for two layers, and 1.3\% for three layers; a frequency dependence as strong as that in the cited study is thus not confirmed here.
For this reason, and because the 2.5--97.5\% range spans zero in every case, we adopt a frequency-independent $Q$.

The uppermost layer of the three-layer model is constrained relative to the prior distribution, but its estimate is too unstable to be interpreted as the attenuation of that layer.
As shown in Figure~\ref{fig06}b, the marginal posterior distribution of the uppermost layer (0--9.8~m) of the three-layer model has its maximum near zero, and values above 7\% are almost excluded.
In this sense, unlike the unconstrained layers in the cases with four or more layers, this layer is constrained by the data.
However, its 16--84\% range of [0.4, 3.3]\% is twice as wide as that of the upper layer of the two-layer model, and the standard deviation of its posterior distribution is 0.56 times that of the prior distribution, which is a weaker constraint than for the middle layer (9.8--26.5~m; 0.30 times) and the lower layer (0.19 times).
Moreover, as described below, which of the uppermost and middle layers has the larger $h$ changes with the number of peaks used (Figure~\ref{fig08}b).
The travel-time-weighted average of $h$ over the uppermost and middle layers, which represents 0--26.5~m, is consistent with the value of the upper layer of the two-layer model regardless of the number of peaks.
We attribute the weak constraint on the uppermost layer to the limited number of peaks that are sensitive to its attenuation, as described below (Figure~\ref{fig09}b).

Trade-offs among layers clearly exist, but in the two-layer model $h$ in each layer is nevertheless constrained.
Figure~\ref{fig07} shows the joint distributions of the posterior samples of $h$ in adjacent layers.
Every pair is negatively correlated, which indicates that the observations can be explained by increasing the attenuation of one layer while decreasing that of the other.
In the two-layer model (Figure~\ref{fig07}a), the posterior samples are distributed along an elongated valley, but its spread is relatively narrow, and the DE solution, the posterior median, and the sample with the highest posterior probability agree within about 0.3 percentage points.
The posterior medians of $h$ in the two layers remain within 2.0--2.5\% for the upper layer and 0.9--1.3\% for the lower layer when only the transverse or only the radial component is used, when the number of peaks used is changed (two to four), and when the length of the analysis window is changed; the result therefore does not depend on a particular setting (Table~S1).
In the three-layer model (Figure~\ref{fig07}b,c), the valley is wider, and the three point estimates differ by up to 1.4 percentage points.
This is typical behavior when the posterior distribution is flat and skewed, and it is a reason to treat the point estimates of the three-layer model with caution.
In the three-layer model and in every model with more layers, the DE solution of at least one layer lies at the lower limit of the prior distribution (0\%) and departs greatly from the posterior median (Figure~\ref{fig05}d--g).
Thus, the point estimates for individual layers are unreliable when the number of layers is large.
Conventional methods that seek only point estimates can neither reveal the existence of such trade-offs nor judge whether the estimates are nevertheless constrained; this is the advantage of obtaining the posterior distribution directly.

\subsection{Number of Peaks Used}

When the number of peaks used in the estimation was varied from one to six, $h$ in the two-layer model was stable for two to four peaks, and we took three peaks as the reference.
With only one peak, the widths of the 16--84\% ranges of the posterior distribution of $h$ are 3.1 percentage points in the upper layer and 1.8 percentage points in the lower layer, which are 2.3 and 1.6 times the averages of those with two or more peaks (1.2--1.5 and 0.9--1.3 percentage points, respectively; Figure~\ref{fig08}a).
This is because the height of the first peak is sensitive to the attenuation of both the upper and lower layers (Figure~\ref{fig09}a), and the contributions of the two layers therefore cannot be distinguished with a single peak.
With two to four peaks, the posterior medians are 2.1--2.5\% in the upper layer and 0.9--1.1\% in the lower layer and agree within each other's 16--84\% ranges, and the DE point estimates (2.3--2.5\% in the upper layer and 0.8--0.9\% in the lower layer) are consistent with them.
Meanwhile, the misfit is 14.7--15.5 for two to four peaks but increases to 17.6 for five peaks and 23.7 for six peaks.
With five or more peaks, the normalized residual of the frequency of the fifth peak is as large as 18.9 (4.2--15.2 for the first to fourth peaks) and that of the height of the sixth peak is as large as 31.5 (3.2--9.8 for the first to fifth peaks); 1D theory thus does not reproduce these peaks adequately (Table~S2).
We therefore judged the estimates using five or more peaks to be unreliable and, among two to four peaks for which the results are stable, adopted three peaks to facilitate comparison with the three-layer model.

The number of layers that can be constrained depends on the number of peaks used, but using more peaks does not necessarily increase the number of constrainable layers accordingly.
In the three-layer model, the posterior distribution of the uppermost layer is almost identical to the prior distribution when one or two peaks are used, whereas its width clearly narrows when three or four peaks are used (Figure~\ref{fig08}b).
This is because the attenuation of the uppermost layer appears mainly in the heights of the third and higher peaks (Figure~\ref{fig09}b).
Indeed, the uppermost layer accounts for only 1\% and 6\% of the total sensitivity of the first and second peak heights of the theoretical spectral ratios to $h$, and for 21\% of that of the third peak height.
The normalized residual of the height of the third peak in the three-layer model, however, is 7.8; this peak is thus reproduced less well by theory than the first (2.8) and second (3.7) peaks.
That is, the information that constrains the attenuation of the uppermost layer is limited to the third peak, for which the discrepancy from theory is large, which is probably why the uppermost layer is only weakly constrained in the three-layer model.

\subsection{Magnitude of the Estimated Attenuation}

When converted to $Q_s = (2h)^{-1}$, the estimated attenuation falls within the range of $Q_s$ reported for unconsolidated sediments, which indicates that realistic values were obtained.
The posterior medians and 16--84\% ranges of the two-layer model correspond to $Q_s$ = 24 [18, 37] in the upper layer and $Q_s$ = 44 [30, 80] in the lower layer.
\citet{Wang1994} determined $Q_s$ of individual layers of the unconsolidated sediments of the upper Mississippi embayment from the pulse widths of refracted $SH$-wave first arrivals and obtained values of 10--60.
Our median $Q_s$ values for the two layers both fall within this range.
From these values, they obtained an empirical relation between $Q_s$ and $V_s$,
\begin{eqnarray}
  Q_s = 0.08\,V_s + 6.99 \pm 12.10,
  \label{e:wang}
\end{eqnarray}
where $V_s$ is in m/s.
Using the layer thickness divided by the $S$-wave travel time as the $V_s$ representative of each layer (170~m/s for the upper layer and 235~m/s for the lower layer), equation~(\ref{e:wang}) gives $Q_s$ = 21 (range of 9--33) for the upper layer and $Q_s$ = 26 (range of 14--38) for the lower layer.
The median for the upper layer (24) lies within this range; the median for the lower layer (44) exceeds the upper end of the range (38), but the lower end of its 16--84\% range (30) lies within the range.
The travel-time-weighted average of $h$ over the two layers, which represents the whole of 0--55.7~m, is 1.7 [1.5, 1.8]\%, that is, $Q_s$ = 30 [27, 34], which falls within $Q_s$ = 23 (range of 11--35) given by equation~(\ref{e:wang}) for $V_s$ of the same depth range (199~m/s).
It should be noted, however, that their study covered 10--70~Hz, a frequency band different from ours (0.3--5.3~Hz).

By contrast, our $Q_s$ values are two to three times larger than those given by the empirical relation of \citet{Campbell2009}.
\citet{Campbell2009} proposed the relation $Q_{\mathrm{ef}} = 7.17 + 0.0276 V_s$ (Model 1) for the sediments of eastern North America, which gives $Q_{\mathrm{ef}}$ = 12 and 14 for $V_s$ of the upper and lower layers, respectively.
$Q_{\mathrm{ef}}$ of \citet{Campbell2009} represents the apparent attenuation that combines the intrinsic attenuation ($Q_{\mathrm{in}}$) and the scattering attenuation ($Q_{\mathrm{sc}}$) ($Q_{\mathrm{ef}}^{-1} = Q_{\mathrm{in}}^{-1} + Q_{\mathrm{sc}}^{-1}$), and that study states that $Q_{\mathrm{sc}}$ is comparable to or greater than $Q_{\mathrm{in}}$ in thick sediments.
In that case, $Q_{\mathrm{in}}$ lies between one and two times $Q_{\mathrm{ef}}$, that is, 12--24 for the upper layer and 14--27 for the lower layer.
Our median $Q_s$ for the upper layer (24) is at the upper end of this range, which is consistent with a value closer to the intrinsic attenuation than to the apparent attenuation.
By contrast, $Q_s$ of the lower layer exceeds this range even at the lower end of its 16--84\% range (30).
For our data as well, fitting the spectral ratios at all frequencies, troughs included, instead of the peaks alone lowers $Q_s$ of the one-layer model from 34 to 24.
Therefore, our $Q_s$, which is based only on the peaks, is less affected by the components of the wavefield that fill the troughs and may be closer to the intrinsic attenuation than to the apparent attenuation, but the value of the lower layer is not explained by the difference between the intrinsic and scattering attenuation alone.

\subsection{Validity of the Posterior Width}

We confirmed that the width of the posterior distribution is not underestimated by comparing it with the scatter due to the choice of earthquakes.
Because our likelihood is a simplified one that corrects for the correlation of the residuals with the effective number of data, it is necessary to check independently whether the width of the resulting posterior distribution is appropriate.
We therefore drew 1000 bootstrap resamples of 73 earthquakes each, with replacement, from the 73 earthquakes, obtained the DE solution for each resample, and compared the scatter of the solutions with the posterior distribution (Figure~\ref{fig10}).
The bootstrap solutions fall within the regions enclosed by the 68\% and 95\% contours of the posterior distribution (Figure~\ref{fig10}a).
In the marginal distributions as well (Figure~\ref{fig10}b,c), the scatter of the bootstrap is smaller than that of the posterior distribution.
The ratio of the half-width of the 68\% range of the posterior distribution to the standard deviation of the bootstrap is 2.4 for the upper layer and 2.1 for the lower layer.
Because the number of earthquakes is 73, the width of the bootstrap itself has an uncertainty of about 8\%, and even allowing for this, the posterior distribution gives a wider uncertainty than the bootstrap.
The posterior distribution without the correction for correlation ($\gamma=1$), shown by the dashed lines in Figure~\ref{fig10}, is comparable to the bootstrap, and the same ratio is 1.1 for the upper layer and 0.9 for the lower layer.
Because the posterior distribution includes the scales of the Laplace likelihood among the unknowns to represent the discrepancy between the actual wavefield and the wavefield assumed in theory, it is expected to estimate a larger scatter than the bootstrap, which does not take the discrepancy from theory into account.
Therefore, ignoring the correlation of the residuals underestimates the width of the posterior distribution, and the posterior distribution obtained here is partly validated in that its scatter is larger than that of the bootstrap.

\section{Conclusions}

We estimated the attenuation of individual layers using earthquake records of a dense vertical array installed in sediments.
By using the MCMC method, we obtained distributions rather than point estimates and, by comparing the prior and posterior distributions, judged whether the attenuation of each layer was sufficiently constrained by the data.

The conclusions are summarized as follows:
\begin{enumerate}
  \item For the earthquake records of a vertical array with ten sensors, we presented a method to estimate the $S$-wave attenuation of near-surface sediments using only the heights and positions of the peaks of the spectral ratios to the deepest sensor. Realistic attenuation was obtained by avoiding the troughs, which cannot be reproduced by 1D viscoelastic theory.
  \item Using a Laplace likelihood corrected for the correlation of the residuals and the MCMC method, we estimated the damping constant $h$ of each layer together with its uncertainty. For the two-layer model with a boundary at a depth of 26.5~m, we obtained 2.1 [1.4, 2.7]\% for the upper layer and 1.1 [0.6, 1.7]\% for the lower layer (posterior median and 16--84\% range). The posterior standard deviations of the two layers are 0.24 and 0.18 times that of the prior distribution, which shows that both are clearly constrained by the data.
  \item The width of the posterior distribution was about twice the scatter of the bootstrap over earthquakes. This is the tendency expected, because the posterior distribution includes, through the scales of the likelihood, the discrepancy between 1D multiple-reflection theory and the actual wavefield.
  \item The attenuation of adjacent layers is negatively correlated and thus subject to trade-offs. In the two-layer model, $h$ in each layer is nevertheless constrained, but with three or more layers, the posterior standard deviation of some layers does not narrow sufficiently and the point estimates are not stable. The number of layers that can be constrained does not correspond to the number of sensors and is limited by the number of peaks, the sensitivity of the peaks to each target layer, and the goodness of fit of theory at those peaks.
  \item No clear frequency dependence of $Q$ was detected in the range of 0.3--5.3~Hz.
\end{enumerate}

\begin{datres}
The earthquake records, derived data, software, and scripts used in this study are available at Zenodo \citep{Kimura2026data}. 
The data are distributed under the Creative Commons Attribution-NonCommercial 4.0 International License (CC BY-NC 4.0) and the code under the MIT License.

Hypocenters and magnitudes in Table~\ref{tab01} are from the unified hypocenter catalog of the Japan Meteorological Agency (JMA; https://www.data.jma.go.jp/eqev/data/bulletin/, last accessed November 2026). Seismic intensities used for event selection are from the Seismic Intensity Database of the JMA (https://www.data.jma.go.jp/eqdb/data/shindo/, last accessed November 2026). The JMA2001 travel-time table \citep{Ueno2002} is distributed with the seismological bulletin of Japan at the same website as the hypocenter catalog. The coastlines in Figure~\ref{fig02} are from Natural Earth (https://www.naturalearthdata.com/, 1:10m Land, public domain). Posterior sampling used emcee version 3.1.6 \citep{Foreman-Mackey2013}.

The supplemental material contains three figures and two tables on the dependence of the estimates on the horizontal component, the fit of the one- and two-layer models to the observed spectral ratios, the peak readings of individual earthquakes, the sensitivity of the two-layer estimates to the analysis settings, and the residuals of individual peaks, together with a note on the interpolation of missing samples.

OpenAI's ChatGPT (GPT-6 Astra, GPT-6.1 Sol, GPT6.2 Astra) and Anthropic's Claude Code (Fable 5.1, Fable 5.2, and Opus 5.5) were used to assist with the development of data analysis and visualization programs, data analysis, and the drafting and editing of the manuscript. 
All AI-assisted outputs were reviewed and verified by the authors, who take full responsibility for the content of this study.
\end{datres}

\section{Declaration of Competing Interests}

The authors acknowledge that there are no conflicts of interest recorded.


\begin{ack}
  This study was financially supported by the Japanese Ministry of Land, Infrastructure, Transport, and Tourism.
  This study was also partially supported by the Japan Society for the Promotion of Science (JSPS) KAKENHI Grant Numbers JP25KJ1221 and JP25K01475.
\end{ack}

\bibliography{ref}

@misc{Kimura2026data,
  author       = {Kimura, Harusato and Sakai, Kimitoshi},
  title        = {Earthquake records from a ten-level vertical array at {O}moto, {I}wate, {J}apan, and layer-specific {S}-wave damping estimated by {MCMC} [{D}ataset]},
  year         = 2026,
  howpublished = {Zenodo, doi: 10.5281/zenodo.24458763},
  publisher    = {Zenodo},
  doi          = {10.5281/zenodo.24458763},
  url          = {https://doi.org/10.5281/zenodo.24458763},
}

@article{Altan2021,
  author  = {Altan, Ege and Solla, Sara A. and Miller, Lee E. and Perreault, Eric J.},
  title   = {Estimating the dimensionality of the manifold underlying multi-electrode neural recordings},
  journal = {PLoS Computational Biology},
  year    = {2021},
  volume  = {17},
  number  = {11},
  pages   = {e1008591},
  doi     = {10.1371/journal.pcbi.1008591}
}

@article{Assimaki2008,
  author  = {Assimaki, Dominic and Li, Wei and Steidl, Jamison H. and Tsuda, Kenichi},
  title   = {Site amplification and attenuation via downhole array seismogram inversion: A comparative study of the 2003 {Miyagi-Oki} aftershock sequence},
  journal = {Bulletin of the Seismological Society of America},
  year    = {2008},
  volume  = {98},
  number  = {1},
  pages   = {301--330},
  doi     = {10.1785/0120070030}
}

@article{Ribatet2012,
  author  = {Ribatet, Mathieu and Cooley, Daniel and Davison, Anthony C.},
  title   = {Bayesian inference from composite likelihoods, with an application to spatial extremes},
  journal = {Statistica Sinica},
  year    = {2012},
  volume  = {22},
  number  = {2},
  pages   = {813--845},
  doi     = {10.5705/ss.2009.248}
}

@article{Foreman-Mackey2013,
  author  = {Foreman-Mackey, Daniel and Hogg, David W. and Lang, Dustin and Goodman, Jonathan},
  title   = {emcee: The {MCMC} Hammer},
  journal = {Publications of the Astronomical Society of the Pacific},
  year    = {2013},
  volume  = {125},
  number  = {925},
  pages   = {306--312},
  doi     = {10.1086/670067}
}

@article{Haskell1960,
  author  = {Haskell, Norman A.},
  title   = {Crustal reflection of plane {SH} waves},
  journal = {Journal of Geophysical Research},
  year    = {1960},
  volume  = {65},
  number  = {12},
  pages   = {4147--4150},
  doi     = {10.1029/JZ065i012p04147}
}

@article{Wang1994,
  author  = {Wang, Zhenming and Street, Ron and Woolery, Edward and Harris, James},
  title   = {{$Q_s$} estimation for unconsolidated sediments using first-arrival {SH} wave critical refractions},
  journal = {Journal of Geophysical Research},
  year    = {1994},
  volume  = {99},
  number  = {B7},
  pages   = {13543--13551},
  doi     = {10.1029/94JB00751}
}

@article{Campbell2009,
  author  = {Campbell, Kenneth W.},
  title   = {Estimates of shear-wave {$Q$} and {$\kappa_0$} for unconsolidated and semiconsolidated sediments in {Eastern North America}},
  journal = {Bulletin of the Seismological Society of America},
  year    = {2009},
  volume  = {99},
  number  = {4},
  pages   = {2365--2392},
  doi     = {10.1785/0120080116}
}

@article{Storn1997,
  author  = {Storn, Rainer and Price, Kenneth},
  title   = {Differential evolution -- A simple and efficient heuristic for global optimization over continuous spaces},
  journal = {Journal of Global Optimization},
  year    = {1997},
  volume  = {11},
  number  = {4},
  pages   = {341--359},
  doi     = {10.1023/A:1008202821328}
}

@article{Thomson2015,
  author  = {Thomson, David J. and Vernon, Frank L.},
  title   = {Unexpected, high-{Q}, low-frequency peaks in seismic spectra},
  journal = {Geophysical Journal International},
  year    = {2015},
  volume  = {202},
  number  = {3},
  pages   = {1690--1710},
  doi     = {10.1093/gji/ggv175}
}

@article{Satoh2006,
  author  = {Satoh, Toshimi},
  title   = {Inversion of {$Q_S$} of deep sediments from surface-to-borehole spectral ratios considering obliquely incident {SH} and {SV} waves},
  journal = {Bulletin of the Seismological Society of America},
  year    = {2006},
  volume  = {96},
  number  = {3},
  pages   = {943--956},
  doi     = {10.1785/0120040179}
}

@article{Parolai2012,
  author  = {Parolai, S. and Wang, R. and Bindi, D.},
  title   = {Inversion of borehole weak motion records observed in {Istanbul} ({Turkey})},
  journal = {Geophysical Journal International},
  year    = {2012},
  volume  = {188},
  number  = {2},
  pages   = {535--548},
  doi     = {10.1111/j.1365-246X.2011.05252.x}
}

@article{Parolai2013,
  author  = {Parolai, S. and Bindi, D. and Ullah, S. and Orunbaev, S. and Usupaev, S. and Moldobekov, B. and Echtler, H.},
  title   = {The {Bishkek} vertical array ({BIVA}): acquiring strong motion data in {Kyrgyzstan} and first results},
  journal = {Journal of Seismology},
  year    = {2013},
  volume  = {17},
  number  = {2},
  pages   = {707--719},
  doi     = {10.1007/s10950-012-9347-y}
}

@article{Fukushima1992,
  author  = {Fukushima, Yoshimitsu and Kinoshita, Shigeo and Sato, Haruo},
  title   = {Measurement of {$Q^{-1}$} for {S} waves in mudstone at {Chikura}, {Japan}: Comparison of incident and reflected phases in borehole seismograms},
  journal = {Bulletin of the Seismological Society of America},
  year    = {1992},
  volume  = {82},
  number  = {1},
  pages   = {148--163},
  doi     = {10.1785/BSSA0820010148}
}

@article{Satoh1995,
  author  = {Satoh, Toshimi and Kawase, Hiroshi and Sato, Toshiaki},
  title   = {Evaluation of local site effects and their removal from borehole records observed in the {Sendai} region, {Japan}},
  journal = {Bulletin of the Seismological Society of America},
  year    = {1995},
  volume  = {85},
  number  = {6},
  pages   = {1770--1789},
  doi     = {10.1785/BSSA0850061770}
}

@article{DeMartin2010,
  author  = {De Martin, Florent and Kawase, Hiroshi and Modaressi-Farahmand Razavi, Ar{\'e}zou},
  title   = {Nonlinear soil response of a borehole station based on one-dimensional inversion during the 2005 {Fukuoka Prefecture Western Offshore} earthquake},
  journal = {Bulletin of the Seismological Society of America},
  year    = {2010},
  volume  = {100},
  number  = {1},
  pages   = {151--171},
  doi     = {10.1785/0120090125}
}

@article{Parolai2010,
  author  = {Parolai, S. and Bindi, D. and Ansal, A. and Kurtulus, A. and Strollo, A. and Zschau, J.},
  title   = {Determination of shallow {S}-wave attenuation by down-hole waveform deconvolution: a case study in {Istanbul} ({Turkey})},
  journal = {Geophysical Journal International},
  year    = {2010},
  volume  = {181},
  number  = {2},
  pages   = {1147--1158},
  doi     = {10.1111/j.1365-246X.2010.04567.x}
}

@article{Fukushima2016,
  author  = {Fukushima, Rintaro and Nakahara, Hisashi and Nishimura, Takeshi},
  title   = {Estimating {S}-wave attenuation in sediments by deconvolution analysis of {KiK-net} borehole seismograms},
  journal = {Bulletin of the Seismological Society of America},
  year    = {2016},
  volume  = {106},
  number  = {2},
  pages   = {552--559},
  doi     = {10.1785/0120150059}
}

@article{Raub2016,
  author  = {Raub, Christina and Bohnhoff, Marco and Petrovic, Bojana and Parolai, Stefano and Malin, Peter and Yanik, Kenan and Kartal, Recai Feyiz and Kili{\c{c}}, Tu{\u{g}}bay},
  title   = {Seismic-wave propagation in shallow layers at the {GONAF-Tuzla} site, {Istanbul}, {Turkey}},
  journal = {Bulletin of the Seismological Society of America},
  year    = {2016},
  volume  = {106},
  number  = {3},
  pages   = {912--927},
  doi     = {10.1785/0120150216}
}

@article{Seylabi2020,
  author  = {Seylabi, Elnaz and Stuart, Andrew M. and Asimaki, Domniki},
  title   = {Site characterization at downhole arrays by joint inversion of dispersion data and acceleration time series},
  journal = {Bulletin of the Seismological Society of America},
  year    = {2020},
  volume  = {110},
  number  = {3},
  pages   = {1323--1337},
  doi     = {10.1785/0120190256}
}

@article{Dreossi2024,
  author  = {Dreossi, Ilaria and Parolai, Stefano},
  title   = {Comparison of near-surface attenuation from surface array-based seismic noise data and borehole weak-motion recordings at the {STIN} test site in northeastern {Italy}},
  journal = {The Seismic Record},
  year    = {2024},
  volume  = {4},
  number  = {2},
  pages   = {102--110},
  doi     = {10.1785/0320230055}
}

@article{Nishizaka2025,
  author  = {Nishizaka, Naoki and Sato, Hiroaki and Tsuji, Takeshi and Ishikawa, Yoshihiko and Nagai, Chiaki and Yamauchi, Yasutomo},
  title   = {Characteristics and controlling factors of seismic site response at a crystalline bedrock site based on quality factor inversion using deep borehole data},
  journal = {Scientific Reports},
  year    = {2025},
  volume  = {15},
  pages   = {13230},
  doi     = {10.1038/s41598-025-96725-w}
}

@article{Ueno2002,
  author  = {Ueno, Hiroshi and Hatakeyama, Shinichi and Aketagawa, Tamotsu and Funasaki, Jun and Hamada, Nobuo},
  title   = {Improvement of hypocenter determination procedures in the {Japan Meteorological Agency}},
  journal = {Quarterly Journal of Seismology},
  year    = {2002},
  volume  = {65},
  pages   = {123--134},
  note    = {in Japanese with English abstract}
}

@article{Akaike1974,
  author  = {Akaike, Hirotugu},
  title   = {A new look at the statistical model identification},
  journal = {IEEE Transactions on Automatic Control},
  year    = {1974},
  volume  = {19},
  number  = {6},
  pages   = {716--723},
  doi     = {10.1109/TAC.1974.1100705}
}

@article{Maeda1985,
  author  = {Maeda, Naoki},
  title   = {A method for reading and checking phase time in auto-processing system of seismic wave data},
  journal = {Zisin (Journal of the Seismological Society of Japan. 2nd ser.)},
  year    = {1985},
  volume  = {38},
  number  = {3},
  pages   = {365--379},
  doi     = {10.4294/zisin1948.38.3_365},
  note    = {in Japanese with English abstract}
}

\end{document}